\documentclass[a4paper,onecolumn,unpublished]{quantumarticle}
\pdfoutput=1
\usepackage[T1]{fontenc}
\usepackage[utf8]{inputenc}
\usepackage[english]{babel}
\usepackage[numbers,sort&compress]{natbib}
\usepackage{amsmath,amssymb,amsthm}
\usepackage{graphicx}
\usepackage{booktabs}
\usepackage{longtable}
\usepackage{array}
\usepackage{tikz}
\usetikzlibrary{positioning,fit,arrows.meta}
\let\textsfdefault\sfdefault
\renewcommand{\sfdefault}{phv}
\usepackage{sansmath}
\let\sfdefault\textsfdefault
\usepackage{hyperref}
\newcommand{\figfont}{\fontfamily{phv}\selectfont\sansmath}

\newtheorem{theorem}{Theorem}
\newtheorem{lemma}{Lemma}
\newcommand{\dref}{d_{\mathrm{ref}}}
\newcommand{\wt}{\mathrm{wt}}
\newcommand{\row}{\operatorname{row}}
\newcommand{\In}{\mathrm{In}}
\newcommand{\Out}{\mathrm{Out}}
\newcommand{\code}[1]{\texttt{#1}}

\begin{document}

\title{Distcert: certified bounds on the distance of quantum CSS codes}
\author{Dongheng Qian}
\email{dhqian2022@gmail.com}
\affiliation{Shanghai Artificial Intelligence Laboratory, Shanghai 200232, China}
\author{Tianyi Li}
\email{tianyi.phys@gmail.com}
\affiliation{Department of Physics, University of Wisconsin--Madison, Madison, Wisconsin 53706, USA}
\maketitle

\begin{abstract}
The distance of a quantum error-correcting code determines how many errors it is guaranteed to correct, but computing it is NP-hard. For many large quantum low-density parity-check codes, the reported distance is therefore either an upper bound found by a heuristic search or the result of an exhaustive search that can be confirmed only by trusting or rerunning the program. We present Distcert, a fast tool that computes certified upper and lower bounds on the distance of Calderbank--Shor--Steane codes and determines the distance exactly when the two bounds meet. Each upper bound comes with an explicit logical operator. Each lower bound comes with a certificate, a record of the branch-and-bound proof carried out by the lower-bound search, which a separate checker verifies step by step from the check matrices alone. On 169 codes with up to 5278 qubits, most of them from published benchmarks, Distcert finds logical operators of the lightest known weight faster than existing searches, by a factor that grows with the distance from about 1.5 to more than 60. Its certified lower bounds are higher on average than those of existing exact solvers at every time we examine, and it proves more distances than any of these solvers. Distcert thus backs every bound it reports with independently checkable evidence while running considerably faster than existing tools.
\end{abstract}

\section{Introduction}

The distance $d$ of a quantum error-correcting code is the smallest number of qubits on which an undetectable error acts nontrivially on the encoded information~\cite{shor1995,calderbank1996,steane1996,gottesman1997}. It sets the guaranteed error-correcting capability of the code and is a central parameter in the design of quantum low-density parity-check (qLDPC) codes~\cite{breuckmann2021}, including hypergraph-product~\cite{tillich2014}, lifted-product~\cite{panteleev2021,panteleev2022}, quantum Tanner~\cite{leverrier2022} and bivariate bicycle codes~\cite{bravyi2024}. The codes of current interest have hundreds to thousands of qubits and distances well above twenty, and computing the distance is NP-hard for both classical~\cite{vardy1997} and quantum codes~\cite{kapshikar2023}. The distance of a large code is therefore often known only through bounds, and the two bounds differ greatly in difficulty. Any nontrivial logical operator gives an upper bound equal to its weight, and verifying such an operator requires only linear algebra over $\mathbb F_2$. A lower bound requires showing that no lighter nontrivial logical operator exists, which in practice means an exhaustive search.

Both kinds of bounds have seen rapid progress. Upper bounds come from information-set searches~\cite{leebrickell1988,leon1988,stern1989}, randomized and evolutionary searches~\cite{qdistrnd,webster2026}, decoders used as searches~\cite{roffe2020,webster2026}, and fast distance estimators~\cite{bhardwaj2026}. Exhaustive methods for lower bounds include Brouwer--Zimmermann-type enumeration~\cite{grassl2006,hernando2026}, linked-cluster searches that grow candidate supports through unsatisfied checks~\cite{kovalev2013,dumer2017}, satisfiability and maximum-satisfiability formulations~\cite{chen2026}, pruned tree searches that certify exact distances of lifted-product and other codes with thousands of qubits~\cite{lee2026}, and tropical partition functions evaluated by dynamic programming and weight-bounded search, which certify distances of codes with up to 31\,200 qubits~\cite{cheng2026}. Proof assistants have entered the problem as well. A verified reduction of the distance to satisfiability has produced distance certificates checked in the Lean proof assistant for bivariate bicycle codes with up to 90 qubits~\cite{ehatamm2026,demoura2021}, and a language-model agent was shown to design searches tailored to the structure of individual codes, with pruning rules and checkers verified in Lean~\cite{hu2026}.

Two requirements make good bounds hard to obtain in practice. The first is speed. New codes are usually found by searching over many candidate codes, and the distance of every candidate must be bounded before the candidates can be compared~\cite{panteleev2021,bravyi2024,qian2026,qldpcchallenge}, so the time needed to reach a tight bound limits how many codes can be examined. The second is reliability. A lower bound obtained by a pruned search is only as reliable as its pruning rules and their implementation, and an unsound rule or a programming error can discard a lighter logical operator without any visible sign. Confirming such a bound requires either trusting the search program or repeating the search independently, which on a large code can take as long as the original search. Formal verification removes the doubt about the rules, but the verified search must then be rerun to the same cutoff, which is expensive for large distances~\cite{hu2026}, and machine-checked satisfiability proofs have so far been limited to small codes~\cite{ehatamm2026}.

In this paper, we present Distcert, a tool that computes upper and lower bounds on the distance of Calderbank--Shor--Steane (CSS) codes faster than existing tools and supports every bound with independently checkable evidence. Its upper-bound search finds light logical operators, each of which certifies an upper bound equal to its weight. Its lower-bound search writes a certificate while it proves the bound. For each weight $W$, the certificate records a branch-and-bound proof that no nontrivial logical operator of weight at most $W$ exists. A separate checker reads the certificate and verifies every step from the check matrices alone. The checker shares no code with the two searches, so a lower bound depends only on the correctness of the checker, whatever algorithm the lower-bound search used. When the two bounds meet, the distance is determined.

We first define the certificates and prove their soundness (Sec.~\ref{sec:certificates}) and describe the tool (Sec.~\ref{sec:tool}). We then compare Distcert with five exact solvers and six upper-bound searches on 169 CSS codes, each run as three randomly relabeled instances for 100 seconds on one CPU core (Sec.~\ref{sec:benchmark}). As reference distance of a code we take the smallest known weight of its nontrivial logical operators. The upper-bound search of Distcert reaches the reference distance faster than the fastest other search, by a factor of about 1.5 for distances up to 16 and of more than 60 for distances above 24, and for eight codes it finds logical operators lighter than any reported so far (Sec.~\ref{sec:upper}). Without any upper bound given, its certified lower bounds reach the reference distance on 297 of the 507 instances within 100 seconds, compared with 212 for the strongest other solver, and they are higher on average at every time from 0.1 to 100 seconds (Sec.~\ref{sec:lower}). The exact mode runs both searches in one process, so that the light logical operators found early tell the lower-bound search which level it must reach. In this mode, Distcert proves the distance of 303 instances, compared with 210 for the strongest other solver, including every distance that any other solver proves, and it finishes first on 203 of the 210 instances proved by both (Sec.~\ref{sec:exact}). The exact mode also proves more distances than the upper and lower modes run side by side with the same CPU time (Sec.~\ref{sec:joint}). We discuss the implications of these results in Sec.~\ref{sec:discussion}.

\section{Certified distance bounds}\label{sec:certificates}

\subsection{Distance of a CSS code}

A CSS code on $n$ qubits is specified by binary check matrices $H_X$ and $H_Z$ with $n$ columns that satisfy $H_X H_Z^{\mathsf T}=0$ over $\mathbb F_2$~\cite{calderbank1996,steane1996}. It encodes $k=n-\operatorname{rank}H_X-\operatorname{rank}H_Z$ logical qubits. We identify a binary vector with its support, and $\wt(v)$ denotes the number of ones of $v$. An $X$-type operator $v$ is undetectable if $H_Z v=0$ and acts trivially on the code space if $v\in\row H_X$. The distances of the two sectors are
\begin{equation}
d_X=\min\{\wt(v): H_Z v=0,\ v\notin\row H_X\},\qquad d_Z=\min\{\wt(v): H_X v=0,\ v\notin\row H_Z\},
\label{eq:distance}
\end{equation}
and the distance of the code is $d=\min(d_X,d_Z)$. Since both sectors have the same form, we write $H$ for the check matrix and $G$ for the stabilizer matrix of the sector at hand, so that $H=H_Z$ and $G=H_X$ for the $X$ sector. A nontrivial logical operator of the sector is a vector $v$ with $Hv=0$ and $v\notin\row G$.

An upper bound $d\le U$ is certified by a nontrivial logical operator $v$ of weight $U$, called a witness. Verifying a witness amounts to checking $Hv=0$ and $v\notin\row G$, that is, one matrix--vector product and one rank comparison over $\mathbb F_2$. A lower bound $d_X\ge W+1$ is equivalent to the statement $P(W)$ that the sector has no nontrivial logical operator of weight at most $W$. Establishing $P(W)$ requires ruling out every vector of weight at most $W$, and the certificates defined in the next subsection record such proofs in a form that can be checked step by step.

\subsection{Certificates}

A certificate proves $P(W)$ for one sector by a search tree, recorded as a stream of records in a binary format. Let $M_W$ be the set of minimum-weight nontrivial logical operators of the sector if their weight is at most $W$, and the empty set otherwise, so that $P(W)$ holds if and only if $M_W=\emptyset$. A node of the tree is a pair $N=(\In,\Out)$ of disjoint sets of qubits, and it covers
\begin{equation}
C(N)=\{v\in M_W:\ \In\subseteq v,\ v\cap\Out=\emptyset\}.
\label{eq:cover}
\end{equation}
A node thus represents the case in which a minimum-weight logical operator contains every qubit in $\In$ and no qubit in $\Out$. The root $(\emptyset,\emptyset)$ covers all of $M_W$. Every node of a complete tree is either expanded by a branching rule or closed by a closure rule. A branching rule replaces a node by children whose covers together contain the cover of the node. A closure rule shows that the cover of a node is empty.

The rules rely on the parity checks that a node leaves unsatisfied. A check $c$ is odd at $N$ if it overlaps $\In$ in an odd number of qubits. Since $Hv=0$, every $v\in C(N)$ meets $c$ in an even number of qubits. As $v$ already contains the odd number of qubits of $c$ that lie in $\In$, it must contain at least one more qubit of $c$, and this qubit lies outside both $\In$ and $\Out$. The simplest branching rule splits on an odd check. If $a_1,\dots,a_r$ are the qubits of $c$ outside $\In\cup\Out$, listed in a fixed priority order, the children are $(\In\cup\{a_i\},\ \Out\cup\{a_1,\dots,a_{i-1}\})$ for $i=1,\dots,r$, and their covers partition $C(N)$. The simplest closure rule packs odd checks. If $h$ odd checks have pairwise disjoint sets of qubits outside $\In\cup\Out$ and $|\In|+h>W$, every $v\in C(N)$ would need weight above $W$, so $C(N)=\emptyset$.

\begin{figure}[tbp]
\centering
\begin{tikzpicture}[
  font=\figfont\footnotesize,
  nd/.style={draw=black!60, rounded corners=2pt, inner sep=2.5pt, fill=white},
  cl/.style={inner sep=1.5pt, text=black!70},
  level distance=11mm,
  level 1/.style={sibling distance=50mm},
  level 2/.style={sibling distance=38mm},
  level 3/.style={sibling distance=20mm},
  edge from parent/.style={draw=black!50, -{Stealth[length=4pt]}}]
\node[nd, fill=blue!6] (root) {$(\{q\},\ \emptyset)$}
  child {node[nd] {$(\{q,a_1\},\ \emptyset)$}
    child {node[cl] {closed by packing}}}
  child {node[nd] {$(\{q,a_2\},\ \{a_1\})$}
    child {node[nd] {$(\{q,a_2,b_1\},\ \{a_1\})$} child {node[cl] {closed by trellis}}}
    child {node[nd] {$(\{q,a_2,b_2\},\ \{a_1,b_1\})$} child {node[cl] {closed by stabilizer}}}}
  child {node[nd] {$(\{q,a_3\},\ \{a_1,a_2\})$}
    child {node[cl] {closed by packing}}};
\node[anchor=west, align=left, text=black!75] at ([xshift=5mm, yshift=4.5mm]root.east)
  {split on an odd check $c$\\that contains $q$ and\\the free qubits $a_1,a_2,a_3$};
\end{tikzpicture}
\caption{Part of the search tree of one level $W$ in a certificate. The node $(\{q\},\emptyset)$ at the top splits on a check $c$ that contains $q$, so that $c$ is odd at this node, and whose free qubits are $a_1,a_2,a_3$. Each node $(\In,\Out)$ lists the qubits that the logical operators it covers must contain and must avoid, and every leaf is closed by a closure rule.}
\label{fig:tree}
\end{figure}
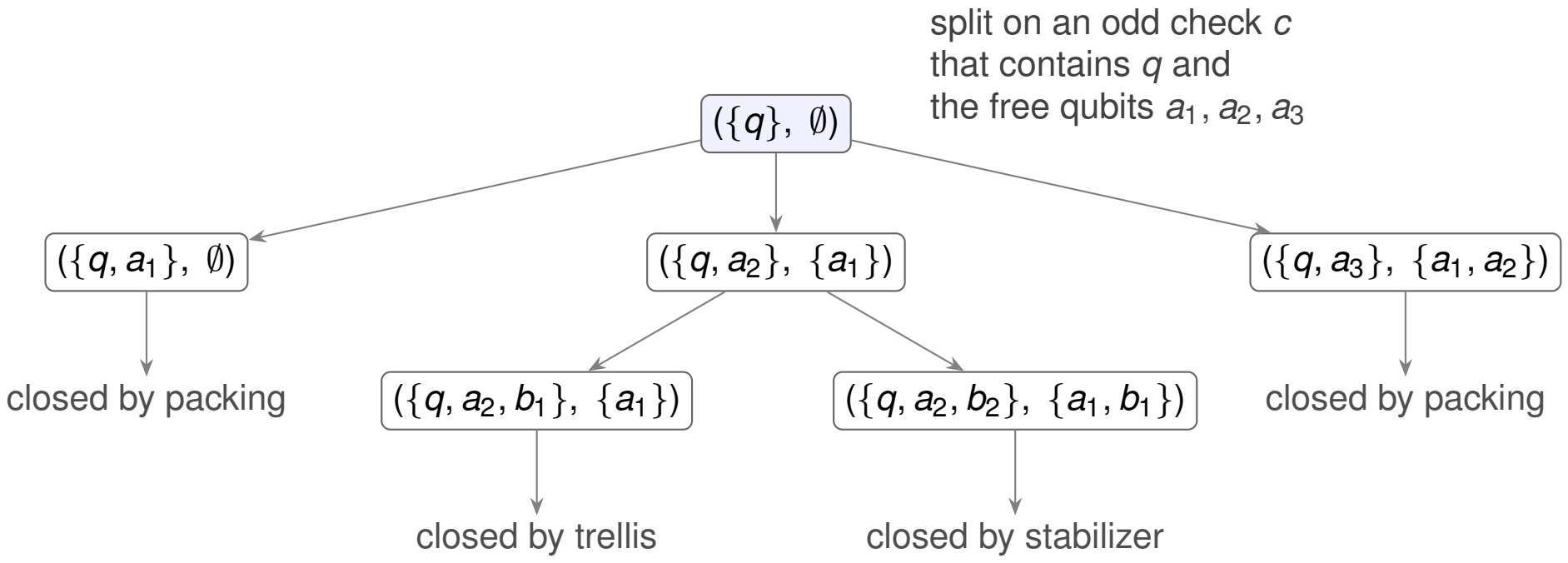

The certificate language contains several more rules of both kinds. Branching rules also split on single qubits, on orbits of verified symmetries, on classes of logical operators and on short cycles of the Tanner graph. Closure rules also use fractional packings of odd checks, the lightening of a candidate by a stabilizer, short enumerations of the remaining completions, trellis dynamic programming along a qubit order, and projections onto small codes. Appendix~\ref{app:rules} lists all rules together with the conditions that the checker verifies. Some branching rules attach further conditions to the subtrees of their children, such as the class of the logical operators they cover, and these conditions enter the covers of the nodes in these subtrees. Figure~\ref{fig:tree} shows part of a tree that uses some of these rules. Every rule refers only to objects that the checker can verify from $H$ and $G$. The header of a certificate declares these objects. They include extra parity checks, given as sums of rows of $H$, which the checker recomputes, and qubit permutations, which the checker verifies to map the row space of $H$ and that of $G$ onto themselves. Several rules use the following property of minimum-weight logical operators~\cite{dumer2017}.

\begin{lemma}\label{lem:irreducible}
If $v\in M_W$, then $Hu\ne 0$ for every nonempty proper subset $u$ of $v$.
\end{lemma}

\begin{proof}
If $Hu=0$, then $u$ and $v+u$ both lie in $\ker H$ and are both lighter than $v$. Since $v=u+(v+u)\notin\row G$, at least one of them is a nontrivial logical operator lighter than $v$, which contradicts the minimality of $v$.
\end{proof}

Some rules discard operators of $M_W$ that are equivalent to operators they keep, either under a verified symmetry or by the addition of a stabilizer. For example, if verified symmetries can move every qubit onto a chosen qubit $q$, every operator in $M_W$ can be moved to one that contains $q$, so a single child containing $q$ suffices, even though some operators in $M_W$ do not contain $q$. Such rules rely on a single canonical operator $v^*$. The certificate header fixes a priority order of the qubits. Of two vectors, the larger is the one that contains the first qubit in this order at which they differ, and $v^*$ is the largest operator in $M_W$. It exists if and only if $M_W$ is nonempty. A split on short cycles that uses symmetries keeps only an image of $v^*$ under a symmetry, and it marks the subtrees of its children.

The soundness of a certificate then follows from the soundness of the individual rules.

\begin{theorem}\label{thm:soundness}
If the checker accepts the tree of level $W$ in a certificate for one sector, then the sector has no nontrivial logical operator of weight at most $W$, and its distance is at least $W+1$.
\end{theorem}

\begin{proof}
Suppose that $M_W$ is nonempty. We follow a path from the root to a leaf and keep at every node $N$ of the path an operator $w_N\in C(N)$, starting with $w_N=v^*$ at the root. At a branching node, the rule yields a child that covers $w_N$ or an image of $w_N$ under a verified symmetry (Appendix~\ref{app:rules}), and the path continues there. If $w_N=v^*$, this child covers $v^*$ itself, unless the rule is a cycle split that uses symmetries, whose subtrees are marked. Hence $w_N=v^*$ outside the marked subtrees. The closure rule at the leaf shows that the leaf covers no operator of $M_W$, or, in the equality case of the stabilizer closure, which is not allowed in marked subtrees, that it does not cover $v^*$. Either way the leaf cannot cover $w_N$, so $M_W=\emptyset$, which is $P(W)$.
\end{proof}

Simple as it is, Theorem~\ref{thm:soundness} has a clear meaning. The correctness of a lower bound depends only on the soundness of each rule and on the checker applying it correctly. It does not depend on how the lower-bound search chose the branches, which rules it tried, or in which order it explored the tree. The checker also uses parity information about the code when it converts a proved level into a bound. If every vector in $\ker H$ has even weight, an even $W$ gives $d\ge W+2$, and if $k=1$ and every nontrivial logical operator has odd weight, an odd $W$ gives $d\ge W+2$. The checker determines these conditions from the matrices by itself.

\subsection{Duality between the two sectors}

Many codes of interest have a symmetry that exchanges the two sectors. Distcert uses such a symmetry to prove a single sector.

\begin{theorem}\label{thm:duality}
Let $\pi$ be a permutation of the qubits that maps every row of $H_Z$ into $\row H_X$ and every row of $H_X$ into $\row H_Z$. Then $\pi$ maps the nontrivial logical operators of the $X$ sector one-to-one onto those of the $Z$ sector of the same weight, so that $d_X=d_Z$.
\end{theorem}

\begin{proof}
The map $\pi$ is a linear bijection that preserves weights and inner products. The two inclusions give $\operatorname{rank}H_Z\le\operatorname{rank}H_X$ and $\operatorname{rank}H_X\le\operatorname{rank}H_Z$, so $\pi(\row H_Z)=\row H_X$ and $\pi(\row H_X)=\row H_Z$. A vector $v$ satisfies $H_Z v=0$ if and only if $v$ is orthogonal to $\row H_Z$, which holds if and only if $\pi(v)$ is orthogonal to $\row H_X$, that is, $H_X\pi(v)=0$. Likewise, $v\notin\row H_X$ if and only if $\pi(v)\notin\row H_Z$.
\end{proof}

The search code may find such a permutation. Like a logical operator, the permutation is used only after both inclusions have been verified by linear algebra, in code separate from the search code. After this verification, a lower bound proved in either sector holds for both, and the lower bound on $d$ is the larger of the two sector bounds instead of the smaller one.

\subsection{Checking}

The checker reads a certificate record by record and accepts a level only when it has verified every record of its tree. If any record is rejected, all lower bounds of the run are void, including those of levels accepted before. A level that ends in a counterexample yields a logical operator found by the checker itself, which is a valid upper bound. The certified lower bound of a sector is the bound given by its largest accepted level.

Checking is not free. Some records, such as a trellis dynamic program or an enumeration of short cycles, cost the checker as much as they cost the lower-bound search, and certificates of hard codes can reach gigabytes after a 100-second run. In the benchmark below, checking took a median of 28 seconds after each 100-second run of the exact mode and 861 seconds after each 1000-second run.

\section{The tool}\label{sec:tool}

Distcert takes the two check matrices and a time limit and runs on one CPU core. Its three modes are the upper mode, which searches for light logical operators; the lower mode, which proves certified lower bounds; and the exact mode, which searches for both bounds and stops when they meet. The upper and lower modes can also bound a single sector. Each mode reports the time at which each bound improved.

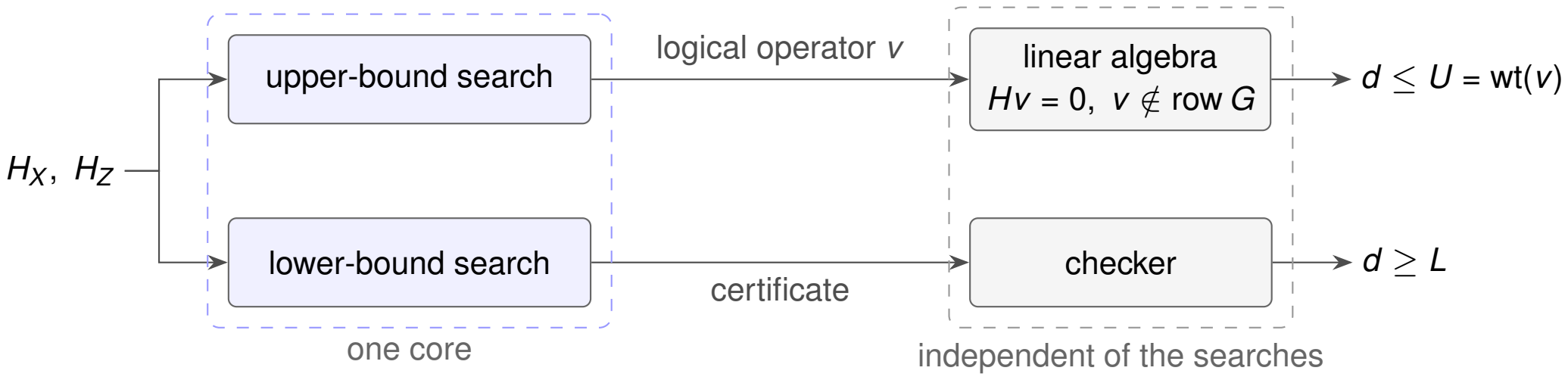
\begin{figure}[tbp]
\centering
\begin{tikzpicture}[
  font=\figfont\footnotesize,
  box/.style={draw=black!60, rounded corners=2pt, align=center, inner sep=4pt, minimum height=2.2em},
  io/.style={align=center, inner sep=2pt},
  arr/.style={-{Stealth[length=5pt]}, black!70},
  node distance=6mm and 7mm]
\node[io] (in) {$H_X,\ H_Z$};
\node[box, right=9mm of in, yshift=8mm, fill=blue!6, minimum width=9em] (ups) {upper-bound search};
\node[box, right=9mm of in, yshift=-8mm, fill=blue!6, minimum width=9em] (lows) {lower-bound search};
\node[box, right=33mm of ups, fill=black!4] (alg) {linear algebra\\[1pt]$Hv=0,\ v\notin \mathrm{row}\,G$};
\node[box, right=33mm of lows, fill=black!4, minimum width=7.5em] (chk) {checker};
\node[io, right=of alg] (U) {$d\le U=\mathrm{wt}(v)$};
\node[io, right=of chk] (L) {$d\ge L$};
\draw[arr] (in.east) -- ++(3mm,0) |- (ups.west);
\draw[arr] (in.east) -- ++(3mm,0) |- (lows.west);
\draw[arr] (ups) -- node[above] {logical operator $v$} (alg);
\draw[arr] (lows) -- node[below] {certificate} (chk);
\node[draw=blue!40, dashed, rounded corners=3pt, fit=(ups)(lows), inner sep=5pt,
      label={[black!60]below:one core}] {};
\draw[arr] (alg) -- (U);
\draw[arr] (chk) -- (L);
\node[draw=black!40, dashed, rounded corners=3pt, fit=(alg)(chk), inner sep=5pt,
      label={[black!60]below:independent of the searches}] {};
\end{tikzpicture}
\caption{Flow of evidence in Distcert. The upper-bound search reports logical operators, which are verified by linear algebra and give the upper bound $U$, and the lower-bound search writes a certificate, which the checker verifies and which gives the lower bound $L$. Both verification steps are independent of the two searches.}
\label{fig:flow}
\end{figure}

The upper mode combines randomized information-set searches~\cite{leebrickell1988,leon1988,stern1989}, including systematic, symmetry-aware and restricted variants, with combinations of basis rows found by collision searches and with local descent. The lower mode explores, level by level, the search tree of Sec.~\ref{sec:certificates} and writes each step as a record of the certificate. It selects among several search procedures according to the row and column weights of the check matrix, the overlaps of its rows and the orbits of verified symmetries. For codes with additional structure, it uses dedicated proofs, such as projections onto smaller codes for hypergraph products and for codes with transport-linked fibers, and a boundary argument for triangular color codes. These proofs are also certificates, written with the rules of Appendix~\ref{app:rules} and verified by the same checker. The exact mode has a lower-bound search and an upper-bound search of its own, whose certificates and logical operators are verified in the same way. It first tests for structures that admit a direct proof, such as those of triangular color codes. Otherwise it runs its two searches in one process. It proves the two sectors level by level and always advances the sector with the lower proved bound, which limits the bound on $d$. The two searches share the core. After an opening search for a first logical operator, the upper-bound search resumes for a short time slice whenever the lower-bound search writes certificate data, and these slices are limited to a share of the running time. A lighter logical operator lowers the level that the lower-bound search must reach, and the run stops when the lower bound meets the upper bound. Figure~\ref{fig:flow} summarizes how the bounds are verified.

\section{Benchmark}\label{sec:benchmark}

\subsection{Codes and instances}

We collected the codes of four published benchmarks, namely the QEDist catalogue~\cite{lee2026}, the tropidist benchmark~\cite{cheng2026}, the codes of Webster, Jacob and Higgott~\cite{webster2026} and the codes bundled with DistQLDPC~\cite{chen2026}. From the qldpc-challenge collection~\cite{qldpcchallenge}, we took a sample of 40 codes with $d\ge 10$, chosen evenly over its code families, and 17 further codes with $d\ge 15$. We also added six two-block group algebra codes of our own construction. After removing duplicates, identified as identical matrices or as isomorphic colored Tanner graphs including an exchange of the two sectors, 316 codes remained. We then removed the codes whose distance Distcert proved within one second in a ten-second run, keeping 20 of them as an easy group. The resulting 169 codes, listed in Appendix~\ref{app:codes}, have between 126 and 5278 qubits and include lifted-product, quantum Tanner, bivariate bicycle, pair-partition, two-block group algebra, tile, generalized bicycle, color and hyperbolic codes. We group them by their initial distance estimate, the smallest weight of a nontrivial logical operator known to us before the benchmark, into groups A ($d\le 16$, 30 codes), B ($17\le d\le 20$, 44 codes), C ($21\le d\le 24$, 38 codes), D ($25\le d\le 32$, 27 codes) and E ($d\ge 33$, 30 codes). The ranges refer to this estimate, so the reference distance of a code (Sec.~\ref{sec:reference}) can lie below the range of its group.

Each code is run as three instances, each obtained by a random permutation of the qubits and of the rows of both check matrices. This gives 507 instances. No tool receives the distance, a symmetry or the code family.

\subsection{Reference distance}\label{sec:reference}

The reference distance $\dref$ of a code is the smallest weight of a nontrivial logical operator known to us. It is the minimum of the weights reported by the benchmark sources and in Ref.~\cite{hu2026}, the weights found by any tool in any of our runs, and the weights found in longer searches that we ran before the benchmark. It is an upper bound on $d$ and equals $d$ for every code whose distance any tool proved. We say that an upper bound reaches $\dref$ when it equals $\dref$, which means that the tool found a logical operator as light as the lightest known one, and that a lower bound reaches $\dref$ when it equals $\dref$, which proves $d=\dref$.

\subsection{Tools and protocol}

\begin{table}[tbp]
\centering\small
\caption{Tools in the comparison. Lower-bound tools report the distance when their search completes, and upper-bound tools report logical operators. The implementations of sQetch, run on a CPU, and of Stern's algorithm are our own. All tools except DistQLDPC and QEDist work on one sector at a time.}
\label{tab:tools}
\begin{tabular}{@{}ll@{}}
\toprule
tool & bounds \\
\midrule
DistQLDPC (CC and MaxSAT)~\cite{chen2026} & lower, upper \\
QEDist~\cite{lee2026} & lower, upper \\
tropidist~\cite{cheng2026} & lower, upper \\
dist-m4ri (CC and RW)~\cite{dumer2017,distm4ri} & lower, upper (CC); upper (RW) \\
QDistEvol, QDistRnd~\cite{qdistrnd,webster2026} & upper \\
BP-OSD search~\cite{roffe2020,webster2026} & upper \\
sQetch~\cite{bhardwaj2026} & upper \\
Stern~\cite{stern1989} & upper \\
\bottomrule
\end{tabular}
\end{table}

Table~\ref{tab:tools} lists the tools we compare. We abbreviate the connected-cluster methods as CC and the random-window search of dist-m4ri as RW. Tools that work on one sector at a time, and the upper and lower modes of Distcert, are run on each sector separately, and the two runs are combined into a bound on $d$ as if the two sectors had shared one core in alternation. While both sectors are still running, each gets half of the core, so an event at time $\tau$ of a sector's own run counts as occurring at time $2\tau$. Once one sector has finished, the other gets the whole core. For codes with an exchange of the two sectors that Distcert verifies, its upper and lower modes search one sector only, as they do when they bound $d$. These two modes try to find such an exchange on every code before they search, and the time this takes, which we measured separately on the same processor, is added to their times.

Every run uses one core of an Intel Xeon Platinum 8260 processor at 2.4\,GHz and at most 4\,GiB of memory. Each instance is run for 100 seconds by every tool. The 57 codes of groups D and E are also run for 1000 seconds, one instance per code, by Distcert, DistQLDPC (CC), QEDist, tropidist and dist-m4ri (CC). One-time compilation is not timed for any tool, and for Distcert neither are the loading of its compiled kernels nor the check that the input matrices define a CSS code, whose result the search does not use and which takes a median of 0.01 seconds and at most 0.6 seconds; all other startup and preprocessing is timed. The times of Distcert exclude checking, and its lower bounds count only levels that the checker accepted after the run. All other tools were run by us under the same conditions, and their bounds are those reported in the output of these runs.

\section{Results}\label{sec:results}

\subsection{Upper bounds}\label{sec:upper}

\begin{table}[tbp]
\centering\small
\caption{Median time in seconds until the upper bound reaches $\dref$, per group. An entry above 100 seconds means that the upper bound did not reach $\dref$ within 100 seconds on at least half of the instances of the group.}
\label{tab:upper}
\begin{tabular}{@{}lrrrrrrr@{}}
\toprule
group & \textbf{Distcert} & Stern & dist-m4ri (RW) & sQetch & QDistEvol & QDistRnd & BP-OSD \\
\midrule
A ($d\le 16$) & \textbf{0.029} & 0.049 & 0.043 & 0.061 & 0.41 & 0.47 & 4.8 \\
B ($17\le d\le 20$) & \textbf{0.023} & 0.043 & 0.060 & 0.49 & 2.2 & 2.7 & $>100$ \\
C ($21\le d\le 24$) & \textbf{0.060} & 0.99 & 1.2 & 46.3 & 63.3 & $>100$ & $>100$ \\
D ($25\le d\le 32$) & \textbf{0.047} & 3.6 & 15.2 & $>100$ & $>100$ & $>100$ & $>100$ \\
E ($d\ge 33$) & \textbf{1.5} & $>100$ & $>100$ & $>100$ & $>100$ & $>100$ & $>100$ \\
\bottomrule
\end{tabular}
\end{table}

\begin{figure}[tbp]
\centering
\includegraphics[width=\textwidth]{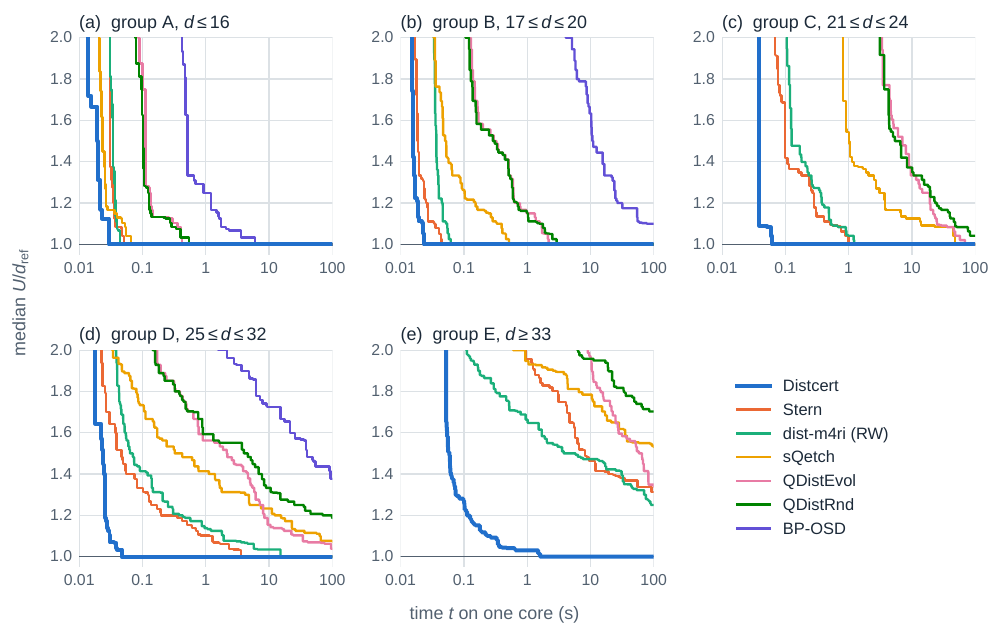}
\caption{Median ratio $U/\dref$ of the upper bound to the reference distance within time $t$, for the upper mode of Distcert and the six other upper-bound searches. Panels (a)--(e) show groups A--E.}
\label{fig:upper}
\end{figure}

We first compare the upper mode with the six other upper-bound searches. Table~\ref{tab:upper} lists the median time until the upper bound reaches $\dref$, and Fig.~\ref{fig:upper} shows the median ratio $U/\dref$ over time. The upper mode of Distcert reaches $\dref$ within a median of 0.023 to 0.060 seconds in groups A to D, whereas the fastest other search in each of these groups, Stern's algorithm or dist-m4ri (RW), needs 0.04 to 3.6 seconds. The advantage grows with the distance, from a factor of 1.5 in group A and 1.9 in group B to 17 in group C and 77 in group D. In group E, the upper mode needs a median of 1.5 seconds, and none of the other searches reaches $\dref$ on most instances within 100 seconds. Over all 507 instances, the upper mode reaches $\dref$ within 0.1, 1 and 100 seconds on 334, 434 and 471 instances. For dist-m4ri (RW) the corresponding numbers are 190, 276 and 404, and for Stern's algorithm 173, 262 and 376.

\begin{table}[tbp]
\centering\small
\caption{Codes for which Distcert found logical operators lighter than any reported in the literature and than those found by all other searches. Listed, the weight listed by the source; found, the smallest weight found by Distcert in the benchmark runs. Code names follow Appendix~\ref{app:codes}.}
\label{tab:lighter}
\begin{tabular}{@{}llrrrr@{}}
\toprule
code & family & $n$ & $k$ & listed & found \\
\midrule
bb\_n1728\_k4 & bivariate bicycle & 1728 & 4 & $\le 64$ & 60 \\
bb\_n2016\_k8 & bivariate bicycle & 2016 & 8 & $\le 54$ & 48 \\
bb\_n2160\_k8 & bivariate bicycle & 2160 & 8 & $\le 64$ & 62 \\
bb\_n3024\_k4 & bivariate bicycle & 3024 & 4 & $\le 72$ & 58 \\
461\_10\_61 & generalized bicycle & 461 & 10 & $\le 61$ & 58 \\
662\_60\_92\_b & generalized bicycle & 662 & 60 & $\le 92$ & 90 \\
674\_86\_88 & generalized bicycle & 674 & 86 & $\le 88$ & 87 \\
682\_2\_99 & generalized bicycle & 682 & 2 & $\le 99$ & 85 \\
\bottomrule
\end{tabular}
\end{table}

The upper-bound searches of Distcert also improve the known bounds of several codes. Table~\ref{tab:lighter} lists the eight codes for which Distcert found logical operators lighter than any reported in the literature and lighter than those found by all other searches in the benchmark runs, each verified from its support. They are four bivariate bicycle codes with 1728 to 3024 qubits and four generalized bicycle codes of the qldpc-challenge collection. For 674\_86\_88 and 682\_2\_99, the longer searches that we ran before the benchmark (Sec.~\ref{sec:reference}) had found logical operators of weights 84 and 79, which are their reference distances in Appendix~\ref{app:codes}.

\subsection{Lower bounds}\label{sec:lower}

\begin{table}[tbp]
\centering\small
\caption{Lower bounds without a given upper bound on the 507 instances. Left, number of instances whose lower bound reaches $\dref$ within the given time. Right, mean ratio $L/\dref$ at the same times. The entries of Distcert count only levels accepted by the checker.}
\label{tab:lower}
\begin{tabular}{@{}lrrrrcrrrr@{}}
\toprule
& \multicolumn{4}{c}{instances with $L=\dref$} & & \multicolumn{4}{c}{mean $L/\dref$} \\
\cmidrule{2-5}\cmidrule{7-10}
tool & 0.1\,s & 1\,s & 10\,s & 100\,s & & 0.1\,s & 1\,s & 10\,s & 100\,s \\
\midrule
\textbf{Distcert} (lower mode) & \textbf{33} & \textbf{119} & \textbf{235} & \textbf{297} & & \textbf{0.496} & \textbf{0.760} & \textbf{0.833} & \textbf{0.876} \\
DistQLDPC (CC) & 10 & 48 & 139 & 212 & & 0.393 & 0.572 & 0.747 & 0.807 \\
QEDist & 0 & 12 & 24 & 83 & & 0.092 & 0.419 & 0.605 & 0.720 \\
dist-m4ri (CC) & 3 & 21 & 32 & 64 & & 0.354 & 0.514 & 0.613 & 0.700 \\
tropidist & 0 & 0 & 29 & 73 & & 0.000 & 0.071 & 0.538 & 0.690 \\
DistQLDPC (MaxSAT) & 0 & 0 & 0 & 8 & & 0.011 & 0.059 & 0.163 & 0.333 \\
\bottomrule
\end{tabular}
\end{table}

We next ask how far a certified lower bound gets when no upper bound is given. Table~\ref{tab:lower} counts the instances whose lower bound reaches $\dref$ and gives the mean ratio $L/\dref$, which also credits progress on unsolved instances. Within 100 seconds, the lower mode reaches $\dref$ on 297 instances and DistQLDPC (CC) on 212. Compared instance by instance with DistQLDPC (CC), the lower bound of Distcert is higher on 322 instances and lower on 35 at 0.1 seconds, higher on 428 and lower on 11 at one second, higher on 350 and lower on 7 at ten seconds, and higher on 287, equal on 212 and lower on 8 at 100 seconds.

\begin{figure}[tbp]
\centering
\includegraphics[width=\textwidth]{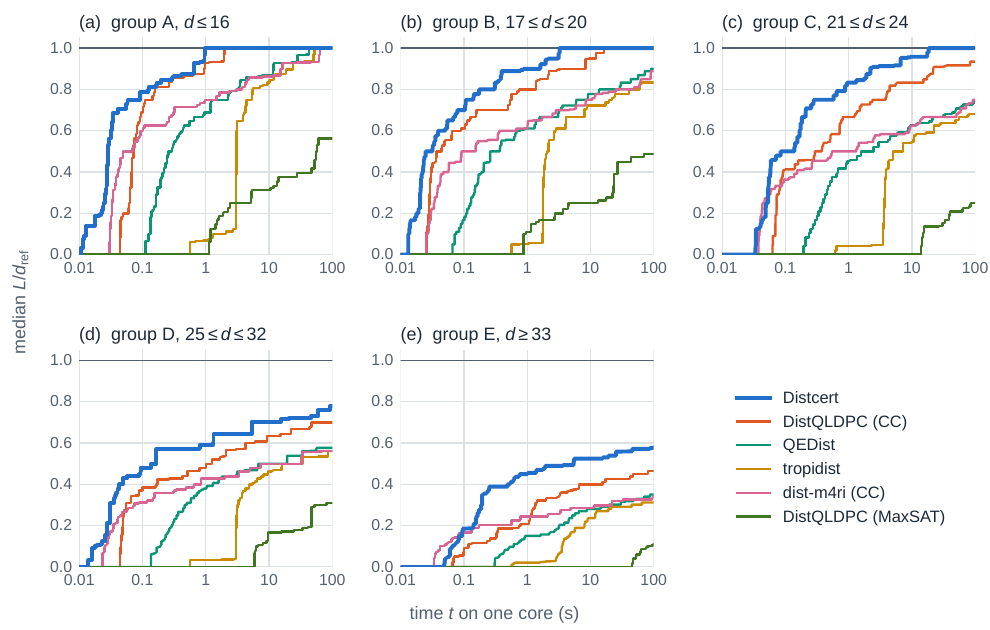}
\caption{Median ratio $L/\dref$ of the lower bound to the reference distance within time $t$, for the lower mode of Distcert and the five other lower-bound tools, with no upper bound given. Panels (a)--(e) show groups A--E.}
\label{fig:lower}
\end{figure}

\begin{figure}[tbp]
\centering
\includegraphics[width=\textwidth]{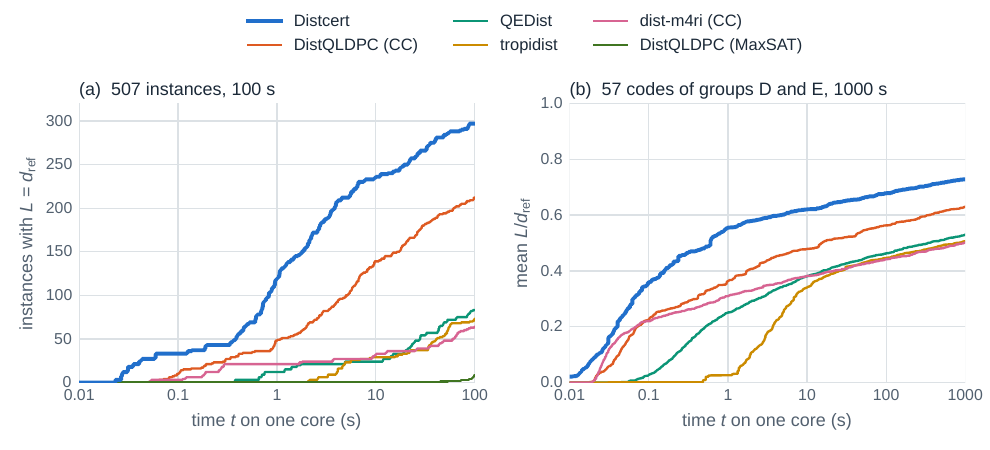}
\caption{(a) Number of instances whose lower bound reaches $\dref$ within time $t$, in the 100-second runs. (b) Mean ratio $L/\dref$ over the 57 codes of groups D and E, one instance each, in separate 1000-second runs.}
\label{fig:lowerlong}
\end{figure}

Figure~\ref{fig:lower} shows that the median lower bound of Distcert is the highest in every group from 0.1 seconds on. The gap to $\dref$ is largest in group E, where 9 of 90 instances reach $\dref$ within 100 seconds and the mean ratio is 0.570. Figure~\ref{fig:lowerlong}(a) shows how the number of instances whose lower bound reaches $\dref$ grows with time, and Fig.~\ref{fig:lowerlong}(b) shows the mean lower bound in the 1000-second runs on groups D and E. In these runs, the lower mode reaches $\dref$ on 12 of the 57 codes, compared with two for DistQLDPC (CC) and tropidist and none for QEDist and dist-m4ri (CC), and its mean ratio after 1000 seconds is 0.728. Checking the certificates took a median of 44 seconds per sector after the 100-second runs and 771 seconds after the 1000-second runs.

\subsection{Exact distances}\label{sec:exact}

\begin{table}[tbp]
\centering\small
\caption{Number of the 507 instances whose distance each tool proves within the given time.}
\label{tab:exact}
\begin{tabular}{@{}lrrrr@{}}
\toprule
tool & $t\le 0.1$\,s & $t\le 1$\,s & $t\le 10$\,s & $t\le 100$\,s \\
\midrule
\textbf{Distcert} (exact mode) & \textbf{60} & \textbf{144} & \textbf{234} & \textbf{303} \\
DistQLDPC (CC) & 10 & 45 & 139 & 210 \\
QEDist & 0 & 12 & 24 & 81 \\
dist-m4ri (CC) & 3 & 21 & 32 & 64 \\
tropidist & 0 & 0 & 25 & 70 \\
DistQLDPC (MaxSAT) & 0 & 0 & 0 & 8 \\
\bottomrule
\end{tabular}
\end{table}

\begin{figure}[tbp]
\centering
\includegraphics[width=\textwidth]{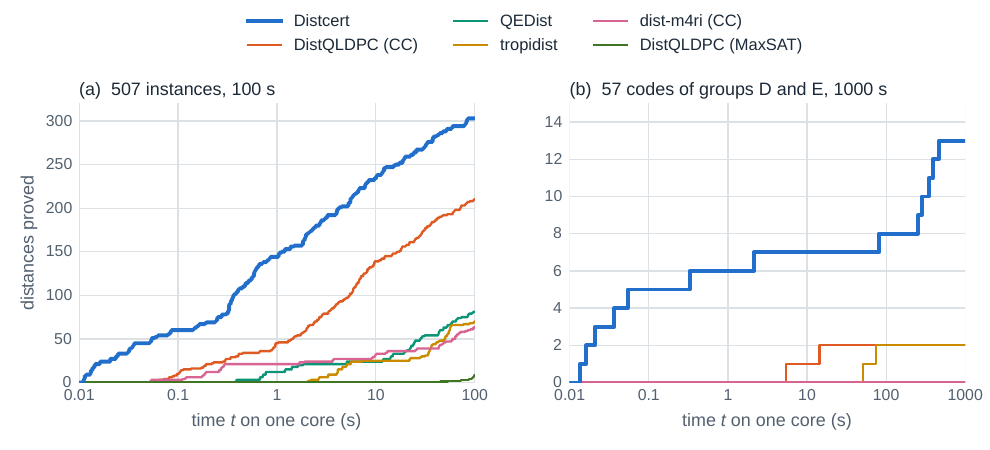}
\caption{Number of distances proved within time $t$. (a) All 507 instances, 100 seconds per run. (b) The 57 codes of groups D and E, one instance each, in separate 1000-second runs. QEDist and dist-m4ri (CC) prove none of these distances.}
\label{fig:exact}
\end{figure}

The exact mode runs its own lower-bound and upper-bound searches in one process with a shared schedule (Sec.~\ref{sec:tool}), so that a lighter logical operator lowers the level that the lower-bound search must reach, and it proves a distance when its own lower bound meets its own upper bound. Table~\ref{tab:exact} and Fig.~\ref{fig:exact}(a) count the distances each tool proves in this sense and show that the exact mode of Distcert proves 303 of the 507 distances within 100 seconds and 60 within 0.1 seconds, whereas the strongest other solver, DistQLDPC (CC), proves 210 and 10. Counted by code, Distcert proves all three instances of 101 codes and DistQLDPC (CC) of 68. Every distance that another tool proves is also proved by Distcert, and among the 210 instances proved by both Distcert and DistQLDPC (CC), Distcert finishes first on 203. The advantage grows with the distance. Distcert proves 87 of 90 instances in group A, 117 of 132 in B, 75 of 114 in C, 15 of 81 in D and 9 of 90 in E, compared with 75, 84, 45, 6 and 0 for DistQLDPC (CC). The median search time of the distances that Distcert proves is 0.25 seconds in group A, 1.8 seconds in group B and 9.6 seconds in group C.

Longer runs extend the same trend to the hardest codes. As shown in Fig.~\ref{fig:exact}(b), with 1000 seconds on the 57 codes of groups D and E, Distcert proves 13 distances, of which 8 within the first 100 seconds, while DistQLDPC (CC) and tropidist prove two each and QEDist and dist-m4ri (CC) none. After 1000 seconds, the mean ratio $L/\dref$ of the lower bound to the reference distance is 0.746 for Distcert, 0.630 for DistQLDPC (CC), 0.530 for QEDist, 0.506 for tropidist and 0.501 for dist-m4ri (CC).

The upper bound of the exact mode reaches $\dref$ within 0.01, 0.1, 1 and 100 seconds on 285, 398, 438 and 458 instances, compared with 8, 126, 212 and 347 for DistQLDPC (CC). On the remaining 49 instances, all in groups D and E, its upper bound can remain well above $\dref$, as for the bivariate bicycle code bb\_n2592\_k8 with $\dref=36$, where it ends at 52 to 62. The upper mode is the better choice on such codes (Sec.~\ref{sec:upper}).

\subsection{Joint and separate searches}\label{sec:joint}

\begin{figure}[tbp]
\centering
\includegraphics[width=\textwidth]{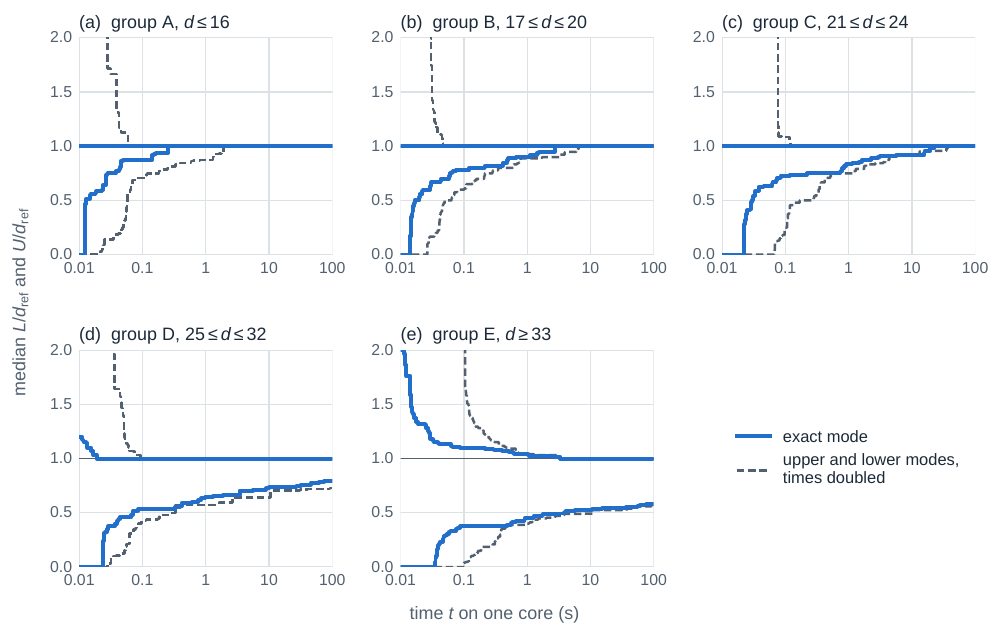}
\caption{Median ratios $L/\dref$ (below 1) and $U/\dref$ (above 1) of the lower and upper bounds to the reference distance within time $t$, for the exact mode of Distcert (solid) and for its upper and lower modes run separately with their times doubled (dashed). Panels (a)--(e) show groups A--E.}
\label{fig:joint}
\end{figure}

The exact mode searches for both bounds in one process. A natural alternative runs the upper and the lower mode side by side and stops when their bounds meet. To compare the two at the same CPU time, we let the two modes take turns on one core, which doubles their times. Figure~\ref{fig:joint} shows that, after the first few hundredths of a second, the median bounds of the joint search are at least as good as those of the separate searches in every group. Counted this way, the two separate modes prove 27, 67, 211 and 284 distances within 0.1, 1, 10 and 100 seconds, compared with 60, 144, 234 and 303 for the exact mode. Within 100 seconds, the exact mode proves 28 distances that the separate modes taking turns do not, and they prove nine that it does not, namely the three instances of each of three codes, two pair-partition codes and one lifted-product code. Even with a core each, that is, without doubling their times, the separate modes prove 33, 118, 232 and 297 distances, still fewer than the exact mode at every time.

\section{Discussion}\label{sec:discussion}

Our results show that backing distance bounds with independently checkable evidence need not make them slower to obtain. On 169 codes, most of them from published benchmarks, the upper mode of Distcert, whose logical operators are checked by linear algebra, reaches the reference distances faster than the fastest existing search, by more than a factor of 60 for distances above 24. Its lower and exact modes write a certificate for every lower bound and still prove more lower bounds and distances, and prove them faster, than existing exact solvers. Checking the certificates takes extra time, a median of 28 seconds after a 100-second run of the exact mode, which the time comparisons above do not include. Because a certificate can be checked by anyone who has the check matrices and the checker, a distance claim backed by a certificate can be reproduced without rerunning the lower-bound search and without trusting the program that found it.

Our work also suggests several directions for future investigation. First, the checker is small compared with the search code, about 2600 lines of code against about 73000, so verifying it formally, for instance in a proof assistant as in Ref.~\cite{hu2026}, would give machine-checked guarantees for every certificate it accepts. Second, the same kind of certificate could cover the fault distance of syndrome-extraction circuits, which several recent tools also address~\cite{lee2026,cheng2026,webster2026}. Third, the hardest codes in our benchmark, with distances above 40 and thousands of qubits, remain far from certified, and parallel searches and longer runs that keep writing certificates are a natural way to approach them.

\section*{Author contributions}

All authors contributed equally to this work. AI models were used in producing this work, for the production of code and calculations, for text and image production, and for bibliographic research. The authors take full responsibility for the content of the paper.

\section*{Code and data availability}

The Distcert software, the specification of its certificate language and the benchmark data used in this paper are available at \url{https://github.com/dhqian/distcert}. The \code{benchmark} directory of the repository holds the 169 codes, the 507 instances and the bound curves of all runs, together with the scripts that draw the figures. In the software, the upper, lower and exact modes are the functions \code{upper\_bound}, \code{lower\_bound} and \code{compute\_distance}, and saved certificates are checked with \code{verify\_certificates}.

\bibliographystyle{plainnat}
\bibliography{refs}

\begin{thebibliography}{32}
\providecommand{\natexlab}[1]{#1}
\providecommand{\url}[1]{\texttt{#1}}
\expandafter\ifx\csname urlstyle\endcsname\relax
  \providecommand{\doi}[1]{doi: #1}\else
  \providecommand{\doi}{doi: \begingroup \urlstyle{rm}\Url}\fi

\bibitem[Bhardwaj et~al.(2026)Bhardwaj, Ma, Meister, King, Bluvstein, Preskill,
  Cain, Xu, and Huang]{bhardwaj2026}
A.~Bhardwaj, M.~Ma, N.~Meister, R.~King, D.~Bluvstein, J.~Preskill, M.~Cain,
  Q.~Xu, and H.-Y. Huang.
\newblock High-rate {qLDPC} processors, 2026.
\newblock arXiv:2607.28795.

\bibitem[Bravyi et~al.(2024)Bravyi, Cross, Gambetta, Maslov, Rall, and
  Yoder]{bravyi2024}
S.~Bravyi, A.~W. Cross, J.~M. Gambetta, D.~Maslov, P.~Rall, and T.~J. Yoder.
\newblock High-threshold and low-overhead fault-tolerant quantum memory.
\newblock \emph{Nature}, 627:\penalty0 778, 2024.
\newblock \doi{10.1038/s41586-024-07107-7}.

\bibitem[Breuckmann and Eberhardt(2021)]{breuckmann2021}
N.~P. Breuckmann and J.~N. Eberhardt.
\newblock Quantum low-density parity-check codes.
\newblock \emph{PRX Quantum}, 2:\penalty0 040101, 2021.
\newblock \doi{10.1103/PRXQuantum.2.040101}.

\bibitem[Calderbank and Shor(1996)]{calderbank1996}
A.~R. Calderbank and P.~W. Shor.
\newblock Good quantum error-correcting codes exist.
\newblock \emph{Phys. Rev. A}, 54:\penalty0 1098, 1996.
\newblock \doi{10.1103/PhysRevA.54.1098}.

\bibitem[Chen et~al.(2026)Chen, Jafari, and Lai]{chen2026}
Y.-F. Chen, S.~M.~R. Jafari, and C.-Y. Lai.
\newblock {SAT}, {MaxSAT}, and {SMT} for {QLDPC} distance computation: {A}
  large-scale empirical study, 2026.
\newblock arXiv:2606.12445.

\bibitem[Cheng et~al.(2026)Cheng, Guo, and Pan]{cheng2026}
B.~Cheng, N.~Guo, and F.~Pan.
\newblock Certifying quantum code and circuit distances at scale, 2026.
\newblock arXiv:2611.08247.

\bibitem[de~Moura and Ullrich(2021)]{demoura2021}
L.~de~Moura and S.~Ullrich.
\newblock The {Lean 4} theorem prover and programming language.
\newblock In \emph{Automated Deduction -- {CADE} 28}, volume 12699 of
  \emph{Lecture Notes in Computer Science}, page 625. Springer, 2021.
\newblock \doi{10.1007/978-3-030-79876-5_37}.

\bibitem[Dumer et~al.(2017)Dumer, Kovalev, and Pryadko]{dumer2017}
I.~Dumer, A.~A. Kovalev, and L.~P. Pryadko.
\newblock Distance verification for classical and quantum {LDPC} codes.
\newblock \emph{IEEE Trans. Inf. Theory}, 63:\penalty0 4675, 2017.
\newblock \doi{10.1109/TIT.2017.2690381}.

\bibitem[Ehatamm et~al.(2026)Ehatamm, Lee, Wu, and Tao]{ehatamm2026}
M.~Ehatamm, Y.~Lee, X.~Wu, and R.~Tao.
\newblock End-to-end formalization of quantum error correction, 2026.
\newblock arXiv:2605.16523.

\bibitem[Gottesman(1997)]{gottesman1997}
D.~Gottesman.
\newblock \emph{Stabilizer Codes and Quantum Error Correction}.
\newblock PhD thesis, California Institute of Technology, 1997.
\newblock arXiv:quant-ph/9705052.

\bibitem[Grassl(2006)]{grassl2006}
M.~Grassl.
\newblock Searching for linear codes with large minimum distance.
\newblock In W.~Bosma and J.~Cannon, editors, \emph{Discovering Mathematics
  with {Magma}}, page 287. Springer, Berlin, 2006.
\newblock \doi{10.1007/978-3-540-37634-7_13}.

\bibitem[Hernando et~al.(2026)Hernando, Quintana-Ort{\'\i}, and
  Grassl]{hernando2026}
F.~Hernando, G.~Quintana-Ort{\'\i}, and M.~Grassl.
\newblock Fast algorithms and implementations for computing the minimum
  distance of quantum codes.
\newblock \emph{ACM Trans. Quantum Comput.}, 7:\penalty0 1, 2026.
\newblock \doi{10.1145/3795877}.

\bibitem[Hu and Zhang(2026)]{hu2026}
H.-Y. Hu and S.-X. Zhang.
\newblock Agent is all you need: {A}n adaptive learner for code distance
  certification at scale, 2026.
\newblock arXiv:2612.06857.

\bibitem[Kapshikar and Kundu(2023)]{kapshikar2023}
U.~Kapshikar and S.~Kundu.
\newblock On the hardness of the minimum distance problem of quantum codes.
\newblock \emph{IEEE Trans. Inf. Theory}, 69:\penalty0 6293, 2023.
\newblock \doi{10.1109/TIT.2023.3286870}.

\bibitem[Kovalev et~al.(2013)Kovalev, Dumer, and Pryadko]{kovalev2013}
A.~A. Kovalev, I.~Dumer, and L.~P. Pryadko.
\newblock Linked-cluster technique for finding the distance of a quantum {LDPC}
  code.
\newblock In \emph{2013 Information Theory and Applications Workshop (ITA)},
  page~1, 2013.
\newblock \doi{10.1109/ITA.2013.6502967}.
\newblock arXiv:1302.1845.

\bibitem[Lee(2026)]{lee2026}
J.~Y. Lee.
\newblock {QEDist}: {P}ractical exact distance certification for stabilizer
  codes, 2026.
\newblock arXiv:2611.21709.

\bibitem[Lee and Brickell(1988)]{leebrickell1988}
P.~J. Lee and E.~F. Brickell.
\newblock An observation on the security of {McEliece's} public-key
  cryptosystem.
\newblock In \emph{Advances in Cryptology -- {EUROCRYPT} '88}, volume 330 of
  \emph{Lecture Notes in Computer Science}, page 275. Springer, 1988.
\newblock \doi{10.1007/3-540-45961-8_25}.

\bibitem[Leon(1988)]{leon1988}
J.~S. Leon.
\newblock A probabilistic algorithm for computing minimum weights of large
  error-correcting codes.
\newblock \emph{IEEE Trans. Inf. Theory}, 34:\penalty0 1354, 1988.
\newblock \doi{10.1109/18.21270}.

\bibitem[Leverrier and Z{\'e}mor(2022)]{leverrier2022}
A.~Leverrier and G.~Z{\'e}mor.
\newblock Quantum {T}anner codes.
\newblock In \emph{2022 IEEE 63rd Annual Symposium on Foundations of Computer
  Science (FOCS)}, page 872, 2022.
\newblock \doi{10.1109/FOCS54457.2022.00117}.

\bibitem[Panteleev and Kalachev(2021)]{panteleev2021}
P.~Panteleev and G.~Kalachev.
\newblock Degenerate quantum {LDPC} codes with good finite length performance.
\newblock \emph{Quantum}, 5:\penalty0 585, 2021.
\newblock \doi{10.22331/q-2021-11-22-585}.

\bibitem[Panteleev and Kalachev(2022)]{panteleev2022}
P.~Panteleev and G.~Kalachev.
\newblock Quantum {LDPC} codes with almost linear minimum distance.
\newblock \emph{IEEE Trans. Inf. Theory}, 68:\penalty0 213, 2022.
\newblock \doi{10.1109/TIT.2021.3119384}.

\bibitem[Pryadko and Zeng()]{distm4ri}
L.~P. Pryadko and W.~Zeng.
\newblock dist-m4ri: {D}istance of a classical or quantum {CSS} code.
\newblock URL \url{https://github.com/QEC-pages/dist-m4ri}.

\bibitem[Pryadko et~al.(2022)Pryadko, Shabashov, and Kozin]{qdistrnd}
L.~P. Pryadko, V.~A. Shabashov, and V.~K. Kozin.
\newblock {QDistRnd}: {A} {GAP} package for computing the distance of quantum
  error-correcting codes.
\newblock \emph{J. Open Source Softw.}, 7:\penalty0 4120, 2022.
\newblock \doi{10.21105/joss.04120}.

\bibitem[Qian and Li(2026)]{qian2026}
D.~Qian and T.~Li.
\newblock Multi-agent discovery of practical quantum {LDPC} codes, 2026.
\newblock arXiv:2608.08996.

\bibitem[Roffe et~al.(2020)Roffe, White, Burton, and Campbell]{roffe2020}
J.~Roffe, D.~R. White, S.~Burton, and E.~Campbell.
\newblock Decoding across the quantum low-density parity-check code landscape.
\newblock \emph{Phys. Rev. Research}, 2:\penalty0 043423, 2020.
\newblock \doi{10.1103/PhysRevResearch.2.043423}.

\bibitem[Shor(1995)]{shor1995}
P.~W. Shor.
\newblock Scheme for reducing decoherence in quantum computer memory.
\newblock \emph{Phys. Rev. A}, 52:\penalty0 R2493, 1995.
\newblock \doi{10.1103/PhysRevA.52.R2493}.

\bibitem[Steane(1996)]{steane1996}
A.~M. Steane.
\newblock Error correcting codes in quantum theory.
\newblock \emph{Phys. Rev. Lett.}, 77:\penalty0 793, 1996.
\newblock \doi{10.1103/PhysRevLett.77.793}.

\bibitem[Stern(1989)]{stern1989}
J.~Stern.
\newblock A method for finding codewords of small weight.
\newblock In \emph{Coding Theory and Applications}, volume 388 of \emph{Lecture
  Notes in Computer Science}, page 106. Springer, 1989.
\newblock \doi{10.1007/BFb0019850}.

\bibitem[Tillich and Z{\'e}mor(2014)]{tillich2014}
J.-P. Tillich and G.~Z{\'e}mor.
\newblock Quantum {LDPC} codes with positive rate and minimum distance
  proportional to the square root of the blocklength.
\newblock \emph{IEEE Trans. Inf. Theory}, 60:\penalty0 1193, 2014.
\newblock \doi{10.1109/TIT.2013.2292061}.

\bibitem[{Unitary Foundation}()]{qldpcchallenge}
{Unitary Foundation}.
\newblock {QEC} challenge submissions.
\newblock URL \url{https://github.com/unitaryfoundation/qldpc-challenge}.

\bibitem[Vardy(1997)]{vardy1997}
A.~Vardy.
\newblock The intractability of computing the minimum distance of a code.
\newblock \emph{IEEE Trans. Inf. Theory}, 43:\penalty0 1757, 1997.
\newblock \doi{10.1109/18.641542}.

\bibitem[Webster et~al.(2026)Webster, Jacob, and Higgott]{webster2026}
M.~Webster, A.~Jacob, and O.~Higgott.
\newblock Distance-finding algorithms for quantum codes and circuits, 2026.
\newblock arXiv:2603.22532.

\end{thebibliography}

\appendix
\section{Rules of the certificate language}\label{app:rules}

Table~\ref{tab:rules} lists the rules of the certificate language, the conditions that the checker verifies for each of them and the reason why each rule is sound. At a node $N=(\In,\Out)$ we write $F$ for the free qubits, those outside $\In\cup\Out$, and $s=H\In$ for the syndrome of $\In$. On entering a node, the checker first tests the four automatic closures of the table, which need no record. Every other node, which we call open, carries exactly one record. At an open node, $s\ne 0$ or $\In=\emptyset$, so every $v\in C(N)$ contains a free qubit.

Several rules use terms, sets of free qubits that every $v\in C(N)$ must meet. A check $c$, a row of $H$ or a declared sum of rows of $H$, gives the term $c\cap F$ when it is odd at $N$. A region is a set $U$ of qubits declared in the header, for which the checker verifies, by comparing the dimensions of the two spaces, that every vector of $\ker H$ supported outside $U$ lies in $\row G$. Every nontrivial logical operator therefore meets $U$, and $U$ gives the term $U\cap F$ when $U\cap\In=\emptyset$. A class term is a vector $f$ declared together with a logical class row $\ell_i$ such that $f+\ell_i\in\row H$, so that $\langle f,v\rangle=\langle\ell_i,v\rangle$ for every $v\in\ker H$. In a subtree whose conditions fix $\langle\ell_i,v\rangle$, it gives the term $f\cap F$ when $\langle f,\In\rangle$ differs from this value.

The header declares the objects that the rules refer to, and the checker verifies each of them when it reads the header. The priority order is a permutation of the qubits, and extra checks are given as sets of rows of $H$ and recomputed. A symmetry is a permutation of the qubits that maps every row of $H$ into $\row H$ and every row of $G$ into $\row G$, so that it maps $M_W$ onto itself. The checker also records whether a symmetry permutes the rows of $H$ and whether it preserves the logical classes, which some rules require. The logical class rows $\ell_1,\dots,\ell_r$ must span, together with the rows of $H$, a space that contains $\ker G$. Every nontrivial logical operator $v$ then has $\langle\ell_i,v\rangle=1$ for some $i$, because a vector of $\ker H$ orthogonal to all $\ell_i$ is orthogonal to $\ker G$ and hence lies in $\row G$. The trellis and projection rules use further header sections, which the table describes.

The class split and the cycle split attach conditions to the subtrees of their children, and these conditions are added to the covers of all nodes in the subtrees. The rules are sound for covers with such conditions, so the proof of Theorem~\ref{thm:soundness} applies unchanged. The symmetry split and the equality case of the stabilizer closure use the canonical operator $v^*$ of Sec.~\ref{sec:certificates}. A cycle split that uses symmetries keeps only an image of $v^*$, so its subtrees are marked, and the equality case is not allowed in them.

{\small
\begin{longtable}{@{}>{\raggedright\arraybackslash}p{2.2cm}>{\raggedright\arraybackslash}p{6.4cm}>{\raggedright\arraybackslash}p{5.5cm}@{}}
\caption{Rules of the certificate language at a node $N=(\In,\Out)$ with free qubits $F$ and syndrome $s=H\In$. Middle, the conditions that the checker verifies. Right, the reason why the rule loses no operator of $C(N)$.}\label{tab:rules}\\
\toprule rule & condition verified by the checker & reason \\ \midrule \endfirsthead
\toprule rule & condition verified by the checker & reason \\ \midrule \endhead
\bottomrule \endlastfoot
\multicolumn{3}{@{}l}{\textbf{Automatic closures} (no record)} \\
weight & $|\In|>W$. & Every $v\in M_W$ has weight at most $W$. \\
zero syndrome & $s=0$, $\In\ne\emptyset$ and $\In\in\row G$. If $\In\notin\row G$, then $\In$ is a nontrivial logical operator of weight at most $W$, and the level fails with this counterexample. & $v=\In$ would be a stabilizer, and $v\supsetneq\In$ contradicts Lemma~\ref{lem:irreducible}. \\
exhausted & $s=0$, $\In=\emptyset$ and $F=\emptyset$. & Only the zero vector remains. \\
full & $s\ne 0$ and $|\In|=W$. & $v$ needs a further qubit to satisfy the checks. \\
\midrule
\multicolumn{3}{@{}l}{\textbf{Branching rules}} \\
term split & A term $t$ with free qubits $a_1,\dots,a_k$ in priority order, or in an order given by the record. Children $(\In\cup\{a_i\},\Out\cup\{a_1,\dots,a_{i-1}\})$. & The first qubit of $v$ in $t$ places $v$ in exactly one child. \\
qubit split & A qubit $q\in F$. Children $(\In\cup\{q\},\Out)$ and $(\In,\Out\cup\{q\})$. & The children partition $C(N)$. \\
symmetry split & Declared symmetries that map $\In$ and $\Out$ onto themselves, that preserve the classes in the subtrees of a class split and that permute the rows of $H$ in those of a cycle split. Their group splits $F$ into orbits $O_1,\dots,O_r$, ordered by their first qubits $\rho_j$ in priority order. Children $(\In\cup\{\rho_j\},\Out\cup O_1\cup\dots\cup O_{j-1})$. & A symmetry maps every $v\in C(N)$ into some child. $v^*$ itself lies in a child, because otherwise this image would be larger than $v^*$. \\
class split & Logical class rows in the header, at a node outside the subtrees of another class split. Child $j$ has the same $(\In,\Out)$ and the conditions $\langle\ell_j,v\rangle=1$ and $\langle\ell_i,v\rangle=0$ for $i<j$. & Every nontrivial logical operator has $\langle\ell_i,v\rangle=1$ for some $i$, so the children partition $C(N)$. \\
cycle split & $\In=\emptyset$, $3\le l\le 12$, every free qubit lies in at least $\delta\ge 3$ rows of $H$, and $W$ is below the Moore bound $n_0(\delta,l+1)$ of Lemma~\ref{lem:moore}. Children $(T,\Out)$ for the sets $T$ of at most $l$ free qubits that form a cycle in the Tanner graph, up to symmetries that permute the rows of $H$, map $\Out$ onto itself and preserve the classes in the subtrees of a class split, each with the condition that $v$ contains no shorter cycle. & By Lemma~\ref{lem:moore}, every $v\in C(N)$ contains a cycle of at most $l$ qubits, and a symmetry maps its shortest cycle onto some $T$. \\
\midrule
\multicolumn{3}{@{}l}{\textbf{Closure rules}} \\
packing & $h$ terms with pairwise disjoint sets of free qubits, and $|\In|+h>W$. & $v$ contains a qubit of each term. \\
fractional packing & Terms $t_j$ with positive integer weights $y_j$, such that the weights of the terms that contain any free qubit sum to at most $D$, and $|\In|+\lceil\sum_j y_j/D\rceil>W$. & $v$ contains at least $\lceil\sum_j y_j/D\rceil$ free qubits. \\
linear & Every vector of $\ker H$ that contains $\In$ and avoids $\Out$ lies in $\row G$, verified by Gaussian elimination. & $C(N)$ lies in this affine space. \\
enumeration & The affine space of the linear rule has dimension at most 16, and enumerating it finds no nontrivial logical operator of weight at most $W$. Otherwise the level fails with the operator found. & As for the linear rule. \\
stabilizer & A sum $g$ of at most 64 rows of $G$ with $2|\In\cap g|>|g|$, or with $2|\In\cap g|=|g|\ne 0$ and the first qubit of $g$ in priority order outside $\In$. The second form is not allowed in marked subtrees. & $v+g$ is a lighter nontrivial logical operator. In the equality case, $v^*+g$ is as light as $v^*$ and larger. \\
subset & A nonempty proper subset $u$ of $\In$ with $Hu=0$. & Lemma~\ref{lem:irreducible}. \\
tail & An odd check, $W-|\In|\le 2$, and no set $C$ of at most $W-|\In|$ free qubits with $HC=s$. & $C=v\setminus\In$ would be such a set. \\
trellis & Rows in $\row H$ and a qubit order declared in the header. Along this order, a dynamic program of width at most 28 finds that every set $C$ of free qubits with $\langle r,C\rangle=\langle r,\In\rangle$ for all these rows $r$ has more than $W-|\In|$ qubits. In a second form, the same holds for every logical row $\ell$ of this header section with the additional condition $\langle\ell,C\rangle=1+\langle\ell,\In\rangle$. & $C=v\setminus\In$ satisfies these conditions. In the second form, the logical rows span, together with the rows of $H$, a space that contains $\ker G$, so some logical row has $\langle\ell,v\rangle=1$. \\
projection & A node in the subtrees of class $j$, and a declared projection $P$ that sums $v$ over disjoint groups of qubits, with projected checks $H'$ whose lifts lie in $\row H$ and a vector $y$ whose lift plus $\ell_j$ lies in $\row H$. Enumerating $\ker H'$, of dimension at most 20, shows that every $u\in\ker H'$ with $\langle y,u\rangle=1$ has weight at least $D>W$. & $Pv\in\ker H'$ and $\langle y,Pv\rangle=\langle\ell_j,v\rangle=1$, so $|v|\ge|Pv|\ge D$. \\
cycle & A node in the subtrees of a cycle split, whose condition excludes cycles of fewer than $l'$ qubits, and a cycle of fewer than $l'$ qubits inside $\In$. & $v\supseteq\In$ would contain such a cycle. \\
\end{longtable}
}

A cycle of the Tanner graph with $j\ge 2$ qubits consists of distinct qubits $q_1,\dots,q_j$ and rows $c_1,\dots,c_j$ of $H$ such that $c_i$ contains $q_i$ and $q_{i+1}$, where $q_{j+1}=q_1$, and $c_{i-1}\ne c_i$, where $c_0=c_j$. For $\delta\ge 2$ let $n_0(\delta,2r+1)=1+\delta\sum_{i<r}(\delta-1)^i$ and $n_0(\delta,2r)=2\sum_{i<r}(\delta-1)^i$. By the Moore bound, a simple graph with minimum degree at least $\delta$ and girth at least $g$ has at least $n_0(\delta,g)$ vertices: for odd $g=2r+1$, the ball of radius $r$ around a vertex is a tree, and for even $g=2r$, so is the union of the balls of radius $r-1$ around the two ends of an edge.

\begin{lemma}\label{lem:moore}
Let $l\ge 3$, and suppose that every qubit of a set $F$ lies in at least $\delta\ge 3$ rows of $H$. Then every nonzero $v\in\ker H$ with $v\subseteq F$ and $|v|<n_0(\delta,l+1)$ contains the qubits of a cycle of the Tanner graph with at most $l$ qubits.
\end{lemma}

\begin{proof}
For every row $c$ of $H$, $|v\cap c|$ is even. We pair up the qubits of $v\cap c$ arbitrarily and join each pair by an edge labeled $c$. In the resulting multigraph $\Gamma$ on the qubits of $v$, every qubit has one edge for each row that contains it, so its degree is at least $\delta$. If two qubits are joined by two edges, they are paired in two different rows and form a cycle with two qubits. Otherwise $\Gamma$ is a simple graph with minimum degree at least $\delta$ and fewer than $n_0(\delta,l+1)$ vertices, so its girth is at most $l$. Let $q_1,\dots,q_j$ be a shortest cycle of $\Gamma$ and $c_i$ the label of the edge between $q_i$ and $q_{i+1}$. Since a row pairs $q_i$ with only one other qubit, $c_{i-1}\ne c_i$, so these qubits and rows form a cycle of the Tanner graph with $j\le l$ qubits.
\end{proof}

\section{Benchmark codes}\label{app:codes}

Table~\ref{tab:codes} lists the 169 benchmark codes by group, with the number of qubits $n$, the number of logical qubits $k$, the reference distance $\dref$ and the collection from which each code was taken. Codes marked ``this work'' are of our own construction, and codes of the qldpc-challenge collection are named after their files in that collection.

{\small
\begin{longtable}{@{}l>{\raggedright\arraybackslash}p{3.6cm}rrr>{\raggedright\arraybackslash}p{3.3cm}@{}}
\caption{The 169 benchmark codes by group (initial distance estimate). $\dref$ is the reference distance; source: the collection the code was taken from (``this work'': codes of our own construction).}\label{tab:codes}\\
\toprule code & family & $n$ & $k$ & $\dref$ & source \\ \midrule \endfirsthead
\toprule code & family & $n$ & $k$ & $\dref$ & source \\ \midrule \endhead
\bottomrule \endlastfoot
\multicolumn{6}{@{}l}{\textbf{Group A} ($d\le 16$, 30 codes)} \\
\texttt{hcc\_17\_n720\_k184} & hyperbolic color & 720 & 184 & 8 & Webster~et~al. \\
\texttt{LS-P31-2X5} & lifted product & 899 & 279 & 8 & QEDist \\
\texttt{HGP\_2866\_256\_8} & hypergraph product & 2866 & 256 & 8 & DistQLDPC \\
\texttt{hcc\_16\_n672\_k172} & hyperbolic color & 672 & 172 & 10 & Webster~et~al. \\
\texttt{hcc\_18\_n720\_k180} & hyperbolic color & 720 & 180 & 10 & Webster~et~al. \\
\texttt{937\_25\_10} & hypergraph product & 937 & 25 & 10 & qldpc-challenge \\
\texttt{848\_8\_11\_b} & topological & 848 & 8 & 11 & qldpc-challenge \\
\texttt{GB\_144\_12\_12} & generalized bicycle & 144 & 12 & 12 & DistQLDPC \\
\texttt{dtc\_w11\_537\_14\_12} & tile (directional) & 537 & 14 & 12 & tropidist \\
\texttt{hcc\_19\_n816\_k204} & hyperbolic color & 816 & 204 & 12 & Webster~et~al. \\
\texttt{126\_16\_14} & generalized bicycle & 126 & 16 & 14 & qldpc-challenge \\
\texttt{Mitten-300} & lifted product (non-Abelian) & 300 & 60 & 14 & QEDist \\
\texttt{320\_64\_14} & balanced product & 320 & 64 & 14 & qldpc-challenge \\
\texttt{code\_w8bb\_144\_6} & bivariate bicycle (weight 8) & 144 & 6 & 15 & tropidist \\
\texttt{TN\_250\_10\_15} & quantum Tanner & 250 & 10 & 15 & DistQLDPC \\
\texttt{350\_71\_15} & check-deletion & 350 & 71 & 15 & qldpc-challenge \\
\texttt{code\_kasai\_372} & pair-partition & 372 & 130 & 16 & tropidist \\
\texttt{NM-P15} & lifted product & 375 & 19 & 16 & QEDist \\
\texttt{Hong-390} & lifted product (non-Abelian) & 390 & 78 & 16 & QEDist \\
\texttt{Mitten-500} & lifted product (non-Abelian) & 500 & 100 & 16 & QEDist \\
\texttt{TT648-k6} & trivariate tricycle & 648 & 6 & 16 & QEDist \\
\texttt{TT840-k9} & trivariate tricycle & 840 & 9 & 16 & QEDist \\
\texttt{KO-GHP882} & lifted product & 882 & 48 & 16 & QEDist \\
\texttt{LP118-1020} & lifted product & 1020 & 136 & 16 & QEDist \\
\texttt{TT1029-k18} & trivariate tricycle & 1029 & 18 & 16 & QEDist \\
\texttt{Pradhan-printed-1054} & lifted product & 1054 & 140 & 16 & QEDist \\
\texttt{Cain-2610} & lifted product & 2610 & 744 & 16 & QEDist \\
\texttt{LS-R75-3X7} & lifted product & 4350 & 1224 & 16 & QEDist \\
\texttt{LS-R81-3X7} & lifted product & 4698 & 1320 & 16 & QEDist \\
\texttt{LS-M45-4X10} & lifted product & 5220 & 1674 & 16 & QEDist \\
\multicolumn{6}{@{}l}{\textbf{Group B} (17--20, 44 codes)} \\
\texttt{qt\_180\_2\_17} & quantum Tanner & 180 & 2 & 17 & DistQLDPC, Webster~et~al. \\
\texttt{tbga\_n254\_k30} & two-block group algebra & 254 & 30 & 17 & this work \\
\texttt{156\_8\_18} & two-block group algebra (non-Abelian) & 156 & 8 & 18 & qldpc-challenge \\
\texttt{qt\_216\_4\_18} & quantum Tanner & 216 & 4 & 18 & DistQLDPC, Webster~et~al. \\
\texttt{240\_16\_18} & two-block group algebra (non-Abelian) & 240 & 16 & 18 & qldpc-challenge \\
\texttt{288\_16\_18} & lifted product & 288 & 16 & 18 & qldpc-challenge \\
\texttt{code\_mm\_324} & multivariate multicycle & 324 & 12 & 18 & tropidist \\
\texttt{BB\_340\_16\_18} & bivariate bicycle & 340 & 16 & 18 & DistQLDPC \\
\texttt{tbga\_n360\_k28} & two-block group algebra & 360 & 28 & 18 & this work \\
\texttt{tbga\_n368\_k18} & two-block group algebra & 368 & 18 & 18 & this work \\
\texttt{372\_44\_18} & lifted product & 372 & 44 & 18 & qldpc-challenge \\
\texttt{PP-372} & pair-partition & 372 & 130 & 18 & QEDist \\
\texttt{RA-4-13N} & radial & 416 & 18 & 18 & QEDist \\
\texttt{LP04-425} & lifted product & 425 & 29 & 18 & QEDist \\
\texttt{NM-P17} & lifted product & 425 & 21 & 18 & QEDist \\
\texttt{code\_kasai\_444} & pair-partition & 444 & 154 & 18 & tropidist \\
\texttt{525\_105\_18} & balanced product & 525 & 105 & 18 & qldpc-challenge \\
\texttt{Mitten-540} & lifted product (non-Abelian) & 540 & 108 & 18 & QEDist \\
\texttt{Hong-550} & lifted product (non-Abelian) & 550 & 110 & 18 & QEDist \\
\texttt{PP-584} & pair-partition & 584 & 150 & 18 & QEDist \\
\texttt{SCE-R1E01} & lifted product & 1428 & 186 & 18 & QEDist \\
\texttt{LS-H33-3X9} & lifted product & 2970 & 1188 & 18 & QEDist \\
\texttt{tbga\_n378\_k32} & two-block group algebra & 378 & 32 & 19 & this work \\
\texttt{492\_18\_19} & tile & 492 & 18 & 19 & qldpc-challenge \\
\texttt{PP-170} & pair-partition & 170 & 8 & 20 & QEDist \\
\texttt{BB\_294\_10\_20} & bivariate bicycle & 294 & 10 & 20 & DistQLDPC \\
\texttt{Radial-352} & radial & 352 & 18 & 20 & QEDist \\
\texttt{Roffe-416} & lifted product & 416 & 18 & 20 & QEDist \\
\texttt{LP04-475} & lifted product & 475 & 31 & 20 & QEDist \\
\texttt{code\_kasai\_492} & pair-partition & 492 & 170 & 20 & tropidist \\
\texttt{512\_8\_20} & bivariate bicycle & 512 & 8 & 20 & qldpc-challenge \\
\texttt{AMC\_522\_6\_20} & Abelian multicycle & 522 & 6 & 20 & DistQLDPC \\
\texttt{NM-P24} & lifted product & 600 & 32 & 20 & QEDist \\
\texttt{RDV600-2} & lifted product & 600 & 36 & 20 & QEDist \\
\texttt{Hong-625} & lifted product (non-Abelian) & 625 & 125 & 20 & QEDist \\
\texttt{Mitten-630} & lifted product (non-Abelian) & 630 & 126 & 20 & QEDist \\
\texttt{856\_218\_20} & unclassified & 856 & 218 & 20 & qldpc-challenge \\
\texttt{KO-925} & lifted product & 925 & 49 & 20 & QEDist \\
\texttt{Tanner-1054} & lifted product & 1054 & 140 & 20 & DistQLDPC, QEDist, Webster~et~al. \\
\texttt{PP-1112} & pair-partition & 1112 & 282 & 20 & QEDist \\
\texttt{lp-f2-1122-148-20-partial} & lifted product & 1122 & 148 & 20 & QEDist \\
\texttt{WG-AJ58} & lifted product & 1972 & 248 & 20 & QEDist, Webster~et~al. \\
\texttt{WG-AJ60} & lifted product & 2040 & 256 & 20 & QEDist, Webster~et~al. \\
\texttt{Cain-4350} & lifted product & 4350 & 1224 & 20 & QEDist \\
\multicolumn{6}{@{}l}{\textbf{Group C} (21--24, 38 codes)} \\
\texttt{qt\_252\_2\_21} & quantum Tanner & 252 & 2 & 21 & DistQLDPC, Webster~et~al. \\
\texttt{336\_20\_21} & two-block group algebra (coset) & 336 & 20 & 21 & qldpc-challenge \\
\texttt{Sabo-1150} & lifted product & 1150 & 50 & 21 & QEDist \\
\texttt{RA-4-17N} & radial & 544 & 18 & 22 & QEDist \\
\texttt{616\_56\_22} & distance-amplified & 616 & 56 & 22 & qldpc-challenge \\
\texttt{Mitten-780} & lifted product (non-Abelian) & 780 & 156 & 22 & QEDist \\
\texttt{904\_230\_22} & pair-partition & 904 & 230 & 22 & qldpc-challenge \\
\texttt{928\_238\_22} & pair-partition & 928 & 238 & 22 & qldpc-challenge \\
\texttt{lp-f4-1088-128-22-w10-f22} & lifted product (GF(4)) & 1088 & 128 & 22 & QEDist \\
\texttt{WG-AJ52} & lifted product & 1768 & 224 & 22 & DistQLDPC, QEDist, Webster~et~al. \\
\texttt{WG-AJ67} & lifted product & 2278 & 284 & 22 & QEDist, Webster~et~al. \\
\texttt{WG-AJ80} & lifted product & 2720 & 336 & 22 & QEDist, Webster~et~al. \\
\texttt{Cain-5278} & lifted product & 5278 & 1480 & 22 & QEDist \\
\texttt{color\_cc\_d23} & color (6.6.6) & 397 & 1 & 23 & tropidist \\
\texttt{qt\_288\_2\_24} & quantum Tanner & 288 & 2 & 24 & DistQLDPC, Webster~et~al. \\
\texttt{320\_16\_24} & bivariate bicycle & 320 & 16 & 24 & qldpc-challenge \\
\texttt{BB360} & bivariate bicycle & 360 & 12 & 24 & QEDist, Webster~et~al., tropidist \\
\texttt{qt\_360\_4\_24} & quantum Tanner & 360 & 4 & 24 & DistQLDPC, Webster~et~al. \\
\texttt{576\_28\_24} & quantum Tanner & 576 & 28 & 24 & qldpc-challenge \\
\texttt{bb\_n576\_k8} & bivariate bicycle & 576 & 8 & 24 & Webster~et~al. \\
\texttt{708\_24\_24} & distance-amplified & 708 & 24 & 24 & qldpc-challenge \\
\texttt{720\_24\_24} & distance-amplified & 720 & 24 & 24 & qldpc-challenge \\
\texttt{721\_18\_24} & tile & 721 & 18 & 24 & qldpc-challenge \\
\texttt{Pradhan-printed-775} & lifted product & 775 & 43 & 24 & QEDist \\
\texttt{Sabo-775} & lifted product & 775 & 43 & 24 & QEDist \\
\texttt{PK-B1-882} & lifted product & 882 & 24 & 24 & QEDist \\
\texttt{Mitten-975} & lifted product (non-Abelian) & 975 & 195 & 24 & QEDist \\
\texttt{HGP\_1105\_1\_24} & hypergraph product & 1105 & 1 & 24 & DistQLDPC \\
\texttt{Xu-1428} & lifted product & 1428 & 184 & 24 & DistQLDPC, QEDist, Webster~et~al. \\
\texttt{PP-1784} & pair-partition & 1784 & 450 & 24 & QEDist \\
\texttt{WG-AJ61} & lifted product & 2074 & 260 & 24 & QEDist, Webster~et~al. \\
\texttt{KO-2075} & lifted product & 2075 & 95 & 24 & QEDist \\
\texttt{KO-2210} & lifted product & 2210 & 276 & 24 & QEDist \\
\texttt{WG-AJ73} & lifted product & 2482 & 308 & 24 & QEDist, Webster~et~al. \\
\texttt{WG-AJ85} & lifted product & 2890 & 356 & 24 & QEDist, Webster~et~al. \\
\texttt{WG-AJ95} & lifted product & 3230 & 396 & 24 & QEDist, Webster~et~al. \\
\texttt{KO-4075} & lifted product & 4075 & 175 & 24 & QEDist \\
\texttt{KO-4114} & lifted product & 4114 & 500 & 24 & QEDist \\
\multicolumn{6}{@{}l}{\textbf{Group D} (25--32, 27 codes)} \\
\texttt{LS-H41-3X8} & lifted product & 2993 & 1025 & 24 & QEDist \\
\texttt{qt\_324\_4\_25} & quantum Tanner & 324 & 4 & 25 & DistQLDPC, Webster~et~al. \\
\texttt{LS-P75-3X7} & lifted product & 4350 & 1200 & 25 & QEDist \\
\texttt{qt\_396\_4\_26} & quantum Tanner & 396 & 4 & 26 & DistQLDPC, Webster~et~al. \\
\texttt{RA-4-23N} & radial & 736 & 18 & 26 & QEDist \\
\texttt{LS-R21-4X5} & lifted product & 861 & 45 & 26 & QEDist \\
\texttt{NM-P41} & lifted product & 1025 & 45 & 26 & QEDist \\
\texttt{tbga\_n378\_k34} & two-block group algebra & 378 & 34 & 27 & this work \\
\texttt{378\_18\_27} & lifted product & 378 & 18 & 27 & qldpc-challenge \\
\texttt{color\_cc\_d27} & color (6.6.6) & 547 & 1 & 27 & tropidist \\
\texttt{tbga\_n378\_k40} & two-block group algebra & 378 & 40 & 28 & this work \\
\texttt{qt\_648\_14\_50} & quantum Tanner & 648 & 14 & 28 & DistQLDPC, Webster~et~al. \\
\texttt{948\_24\_28} & distance-amplified & 948 & 24 & 28 & qldpc-challenge \\
\texttt{qt\_432\_8\_33} & quantum Tanner & 432 & 8 & 29 & DistQLDPC, Webster~et~al. \\
\texttt{qt\_468\_4\_31} & quantum Tanner & 468 & 4 & 29 & DistQLDPC, Webster~et~al. \\
\texttt{qt\_684\_2\_29} & quantum Tanner & 684 & 2 & 29 & DistQLDPC, Webster~et~al. \\
\texttt{841\_1\_29} & topological & 841 & 1 & 29 & qldpc-challenge \\
\texttt{882\_18\_29} & tile & 882 & 18 & 29 & qldpc-challenge \\
\texttt{476\_6\_30} & bivariate bicycle & 476 & 6 & 30 & qldpc-challenge \\
\texttt{qt\_496\_2\_32} & quantum Tanner & 496 & 2 & 30 & DistQLDPC, Webster~et~al. \\
\texttt{660\_8\_30} & lifted product & 660 & 8 & 30 & qldpc-challenge \\
\texttt{899\_18\_30} & tile & 899 & 18 & 30 & qldpc-challenge \\
\texttt{900\_2\_30} & topological & 900 & 2 & 30 & qldpc-challenge \\
\texttt{color\_cc\_d31} & color (6.6.6) & 721 & 1 & 31 & tropidist \\
\texttt{bb\_n648\_k4} & bivariate bicycle & 648 & 4 & 32 & Webster~et~al. \\
\texttt{qt\_648\_10\_71} & quantum Tanner & 648 & 10 & 32 & DistQLDPC, Webster~et~al. \\
\texttt{672\_20\_32} & two-block group algebra (coset) & 672 & 20 & 32 & qldpc-challenge \\
\multicolumn{6}{@{}l}{\textbf{Group E} ($d\ge 33$, 30 codes)} \\
\texttt{qt\_504\_2\_45} & quantum Tanner & 504 & 2 & 34 & DistQLDPC, Webster~et~al. \\
\texttt{qt\_540\_4\_40} & quantum Tanner & 540 & 4 & 34 & DistQLDPC, Webster~et~al. \\
\texttt{BB756} & bivariate bicycle & 756 & 16 & 34 & QEDist, Webster~et~al. \\
\texttt{NM-P83} & lifted product & 2075 & 87 & 34 & QEDist \\
\texttt{LS-P35-3X4} & lifted product & 875 & 35 & 35 & QEDist \\
\texttt{bb\_n1152\_k4} & bivariate bicycle & 1152 & 4 & 36 & Webster~et~al. \\
\texttt{bb\_n1296\_k4} & bivariate bicycle & 1296 & 4 & 36 & Webster~et~al. \\
\texttt{bb\_n2592\_k8} & bivariate bicycle & 2592 & 8 & 36 & Webster~et~al. \\
\texttt{qt\_576\_2\_57} & quantum Tanner & 576 & 2 & 37 & DistQLDPC, Webster~et~al. \\
\texttt{COLOR\_1027\_1\_33to37} & color (6.6.6) & 1027 & 1 & 37 & DistQLDPC \\
\texttt{qt\_612\_2\_52} & quantum Tanner & 612 & 2 & 40 & DistQLDPC, Webster~et~al. \\
\texttt{bb\_n864\_k4} & bivariate bicycle & 864 & 4 & 40 & DistQLDPC, Webster~et~al. \\
\texttt{PK-B3-1270} & lifted product & 1270 & 28 & 42 & QEDist \\
\texttt{360\_8\_43} & bivariate bicycle & 360 & 8 & 43 & qldpc-challenge \\
\texttt{LS-M45-5X9} & lifted product & 4770 & 784 & 46 & QEDist \\
\texttt{544\_16\_48} & two-block group algebra (non-Abelian) & 544 & 16 & 48 & qldpc-challenge \\
\texttt{bb\_n1080\_k4} & bivariate bicycle & 1080 & 4 & 48 & DistQLDPC, Webster~et~al. \\
\texttt{bb\_n2016\_k8} & bivariate bicycle & 2016 & 8 & 48 & Webster~et~al. \\
\texttt{bb\_n2520\_k8} & bivariate bicycle & 2520 & 8 & 50 & Webster~et~al. \\
\texttt{461\_10\_61} & generalized bicycle & 461 & 10 & 58 & qldpc-challenge \\
\texttt{bb\_n3024\_k4} & bivariate bicycle & 3024 & 4 & 58 & Webster~et~al. \\
\texttt{LS-P91-3X7} & lifted product & 5278 & 1456 & 58 & QEDist \\
\texttt{bb\_n1728\_k4} & bivariate bicycle & 1728 & 4 & 60 & Webster~et~al. \\
\texttt{COLOR\_2791\_1\_30to61} & color (6.6.6) & 2791 & 1 & 61 & DistQLDPC \\
\texttt{bb\_n2160\_k8} & bivariate bicycle & 2160 & 8 & 62 & Webster~et~al. \\
\texttt{674\_128\_77} & generalized bicycle & 674 & 128 & 77 & qldpc-challenge \\
\texttt{682\_2\_99} & generalized bicycle & 682 & 2 & 79 & qldpc-challenge \\
\texttt{concat\_steane\_L4} & concatenated Steane & 2401 & 1 & 81 & tropidist \\
\texttt{674\_86\_88} & generalized bicycle & 674 & 86 & 84 & qldpc-challenge \\
\texttt{662\_60\_92\_b} & generalized bicycle & 662 & 60 & 90 & qldpc-challenge \\
\end{longtable}
}

\end{document}